\documentclass[a4paper,11pt]{article}
\ifdefined\pdfoutput
  \pdfoutput=1
\fi

\PassOptionsToPackage{hyperfootnotes=false}{hyperref}
\usepackage{jheppub}
\usepackage[numbers,sort&compress]{natbib}
\usepackage{graphicx}
\usepackage{float}
\usepackage{placeins}
\usepackage{dcolumn}
\usepackage{bm}
\usepackage{amssymb}
\usepackage{slashed}
\usepackage{amsmath}
\usepackage{simplewick}
\usepackage{verbatim}
\usepackage{color}
\usepackage{xcolor}
\usepackage{appendix}
\usepackage{subfig}
\usepackage{multirow}
\usepackage{epstopdf}
\usepackage{hyperref}

\ifdefined\pdfminorversion
\fi
\graphicspath{{figs/}}

\makeatletter
\let\rowinput\@@input
\makeatother
\newcommand{\Sstat}{\mathcal{S}_{\mathrm{stat}}}
\newcommand{\posThree}{21.7--40.8\%}
\newcommand{\posTen}{29.6--41.0\%}

\begin{document}

\title{Probing anomalous quartic gauge couplings with diphotons and missing energy at muon colliders}

\author[a]{Yu-Chen Guo}\emailAdd{ycguo@lnnu.edu.cn}
\author[a]{Jin-Ming Wang}
\author[a]{Ji-Chong Yang}\emailAdd{yangjichong@lnnu.edu.cn}
\affiliation[a]{Center for Theoretical and Experimental High Energy Physics, Department of Physics, Liaoning Normal University, Dalian 116029, China}


\abstract{
We use $\mu^+\mu^-\to\nu\bar\nu\gamma\gamma$ at muon colliders to probe all dimension-eight $M$- and $T$-type operators in our basis that contribute to anomalous $W^+W^-\gamma\gamma$ couplings. A single gradient-boosted decision tree (BDT) per collider energy, using only reconstructed photon kinematics, improves sensitivity over fixed cuts for all operators, including those absent from training. We explain these gains through the separate responses of the Standard Model, interference and quadratic contributions to event selection, imposing partial-wave unitarity bounds event by event. We identify interference- and quadratic-dominated regions of coefficient space. At 10 TeV with a known background, the positive $2\sigma$ BDT thresholds lie in the former for all transverse operators and the latter for all mixed operators. Destructive interference also produces selection-dependent blind points in the event yields. Background normalization uncertainties increase the relative advantage of the BDT and can shift the sensitivity threshold between these regimes. Forward positivity bounds select six positive single-operator directions, for which interference can make a two-sided comparison underestimate the sensitivity gain. Positivity permits $M_7$ alongside $M_1$ despite excluding it in isolation. Their exact amplitude degeneracy restricts this channel to probing $C_{M_1}-C_{M_7}/2$, regardless of luminosity or classifier complexity.
}

\maketitle

\section{Introduction}\label{sec1}
The non-Abelian gauge structure of the Standard Model (SM) relates the interactions among electroweak gauge bosons. Testing the quartic vertices independently of the triple vertices probes whether these relations survive at high energies.

In the SM effective field theory (SMEFT)~\cite{weinberg,SMEFTReview1,SMEFTReview2,SMEFTReview3}, the gauge interactions can be extended by high-dimensional operators contributing to anomalous triple gauge couplings (aTGCs) and anomalous quartic gauge couplings (aQGCs)~\cite{aqgcold,aqgcnew}. While many SMEFT analyses focus on dimension-six operators, dimension-eight operators are of particular interest for quartic interactions~\cite{d81,vbs1,ssww,wastudy,wwstudy,zastudy}. Their coefficients are also subject to positivity constraints~\cite{positivity1,positivity2,positivity3}. Several new-physics models generate dimension-eight operators relevant for aQGCs~\cite{composite1,composite2,extradim,2hdm1,2hdm2,zprime1,zprime2,alp1,alp2,wprime}. In some realizations aQGCs arise at tree level while aTGCs do not~\cite{looportree}. In particular, some models generate dimension-eight terms in the absence of dimension-six terms~\cite{bi1,bi2,bi3,ntgc1,ntgc2,ntgc3,ntgc4,ntgc5,ntgc6,ntgc7}. The aQGCs induced by dimension-eight operators have been extensively studied at the Large Hadron Collider (LHC)~\cite{sswwexp1,sswwexp2,zaexp1,zaexp2,zaexp3,waexp1,zzexp1,zzexp2,wzexp1,wzexp2,wwexp1,wwexp2,wvzvexp,waexp2,zzexp3}.

Anomalous gauge couplings provide a convenient phenomenological parametrization of possible deviations. Vector-boson scattering (VBS) processes are particularly sensitive to quartic gauge interactions and to contributions from higher-dimensional operators whose amplitudes grow with energy~\cite{PhysRevD.108.093009,Eboli:2016kko,Almeida:2020vto}. In this sense, aQGCs and VBS are closely connected: the former describe possible new interactions, while the latter provide one of the most direct experimental handles on them.

Muon colliders provide a particularly attractive environment for such studies~\cite{muoncollider1,muoncollider2,muoncollider4,muoncollider6,muoncollider7,muoncollider8,muoncollider3,muoncollider5,Han:2020uid,Han:2021kes,Aime:2022flm,AlAli:2022ubg}. Compared with hadron colliders, they have cleaner initial states and reduced backgrounds from quantum chromodynamics. Compared with high-energy electron colliders, the larger muon mass suppresses synchrotron-radiation losses, making multi-TeV lepton collisions with high luminosity a plausible long-term target. At multi-TeV energies, weak-gauge-boson radiation from the initial muons is enhanced, so many processes acquire a vector-boson-fusion or vector-boson-scattering character~\cite{muoncollider3,Han:2020uid}. This makes high-energy muon colliders well suited for probing energy-growing effects from dimension-eight aQGC operators.

The process $\mu^+\mu^-\to\nu\bar\nu\gamma\gamma$ has been studied with quantum kernel $k$-means~\cite{Zhang:2025qkkm} and a nested local outlier factor~\cite{Chen:2025nlof}. The latter analysis includes interference in fits to the selected cross sections. Here we ask how much of the excess at the sensitivity threshold comes from interference. A selection that accepts hard photons from the squared anomalous amplitude need not preserve the signed interference with the SM. The distinction matters especially if only one sign of a coefficient is consistent with forward positivity.

We study all seven mixed and six transverse operators that contribute to $WW\gamma\gamma$ in the basis of Eq.~\eqref{eq.2.2}, at center-of-mass energies $\sqrt{s}=3$ and $10~\mathrm{TeV}$. We vary one coefficient at a time and compare a single gradient-boosted decision tree (BDT) per energy with fixed cuts on the same photon observables. By evaluating the SM, interference and quadratic contributions separately, we can identify which changes in the selected rates account for the gain in sensitivity. We also examine the joint contribution of $M_1$ and $M_7$ to determine which combination of their coefficients this process can probe.

Section~\ref{sec2} defines the operators and the partial-wave prescription. Section~\ref{sec3} describes the simulations, conventional selection and counting experiment. Section~\ref{sec4} presents the classifier and simulation checks, analyzes the excess at threshold and tests the effect of background uncertainty. Section~\ref{sec:positivity} examines which coefficient directions survive forward positivity bounds. Section~\ref{sec5} summarizes our findings.

\section{SMEFT description of \texorpdfstring{$WW\gamma\gamma$}{WW gamma gamma} aQGCs}\label{sec2}
\subsection{aQGC operators for \texorpdfstring{$WW\gamma\gamma$}{WW gamma gamma} couplings}\label{sec2.1}
Gauge-boson self-interactions are a direct consequence of the electroweak gauge structure. New physics can modify triple and quartic gauge interactions; however, genuine aQGC effects that do not simultaneously induce anomalous triple-gauge couplings first appear at dimension eight in the linearly realized SMEFT~\cite{Eboli:2016kko,Durieux:2024aqqc,Almeida:2020vto}.

The dimension-eight aQGC Lagrangian contains scalar (longitudinal) operators $\mathcal{O}_{S_i}$, mixed transverse-longitudinal operators $\mathcal{O}_{M_i}$, and transverse operators $\mathcal{O}_{T_i}$~\cite{aqgcold,aqgcnew,Eboli:2016kko}:
\begin{equation}
\mathcal{L}_{\rm aQGC}=\sum_{i=0}^{2}\frac{f_{S_i}}{\Lambda^4}\mathcal{O}_{S_i}+\sum_{i\in\{0,1,2,3,4,5,7\}}\frac{f_{M_i}}{\Lambda^4}\mathcal{O}_{M_i}+\sum_{i\in\{0,1,2,5,6,7,8,9\}}\frac{f_{T_i}}{\Lambda^4}\mathcal{O}_{T_i} .
\end{equation}
We write $C_i=f_i/\Lambda^4$, where $f_i$ is a dimensionless Wilson coefficient and $\Lambda$ the effective field theory (EFT) cutoff. In $C_i$, $i$ is the full operator label, e.g.\ $M_0$ or $T_1$. The $WW\gamma\gamma$ operators are
\begin{equation}
\begin{array}{ll}
\mathcal{O}_{M_0}={\rm Tr}[\widehat{W}_{\mu\nu}\widehat{W}^{\mu\nu}]\times[(D_\beta\Phi)^\dagger D^\beta\Phi],
&\mathcal{O}_{M_1}={\rm Tr}[\widehat{W}_{\mu\nu}\widehat{W}^{\nu\beta}]\times[(D_\beta\Phi)^\dagger D^\mu\Phi],\\
\mathcal{O}_{M_2}=B_{\mu\nu}B^{\mu\nu}\times[(D_\beta\Phi)^\dagger D^\beta\Phi],
&\mathcal{O}_{M_3}=B_{\mu\nu}B^{\nu\beta}\times[(D_\beta\Phi)^\dagger D^\mu\Phi],\\
\mathcal{O}_{M_4}=[(D_\mu\Phi)^\dagger\widehat{W}_{\beta\nu}D^\mu\Phi]\times B^{\beta\nu},
&\mathcal{O}_{M_5}=[(D_\mu\Phi)^\dagger\widehat{W}_{\beta\nu}D^\nu\Phi]\times B^{\beta\mu}+\mathrm{h.c.},\\
\mathcal{O}_{M_7}=(D_\mu\Phi)^\dagger\widehat{W}_{\beta\nu}\widehat{W}^{\beta\mu}D^\nu\Phi,\\
\mathcal{O}_{T_0}={\rm Tr}[\widehat{W}_{\mu\nu}\widehat{W}^{\mu\nu}]\times {\rm Tr}[\widehat{W}_{\alpha\beta}\widehat{W}^{\alpha\beta}],
&\mathcal{O}_{T_1}={\rm Tr}[\widehat{W}_{\alpha\nu}\widehat{W}^{\mu\beta}]\times {\rm Tr}[\widehat{W}_{\mu\beta}\widehat{W}^{\alpha\nu}],\\
\mathcal{O}_{T_2}={\rm Tr}[\widehat{W}_{\alpha\mu}\widehat{W}^{\mu\beta}]\times {\rm Tr}[\widehat{W}_{\beta\nu}\widehat{W}^{\nu\alpha}],
&\mathcal{O}_{T_5}={\rm Tr}[\widehat{W}_{\mu\nu}\widehat{W}^{\mu\nu}]\times B_{\alpha\beta}B^{\alpha\beta},\\
\mathcal{O}_{T_6}={\rm Tr}[\widehat{W}_{\alpha\nu}\widehat{W}^{\mu\beta}]\times B_{\mu\beta}B^{\alpha\nu},
&\mathcal{O}_{T_7}={\rm Tr}[\widehat{W}_{\alpha\mu}\widehat{W}^{\mu\beta}]\times B_{\beta\nu}B^{\nu\alpha}.
\end{array}
\label{eq.2.2}
\end{equation}
Here $\Phi$ is the Higgs doublet and $D_\mu$ its electroweak covariant derivative. The $SU(2)_L$ and $U(1)_Y$ field strengths are $\widehat W_{\mu\nu}=\sum_{a=1}^3 W^a_{\mu\nu}\sigma^a/2$ and $B_{\mu\nu}$, respectively. The $\sigma^a$ are Pauli matrices, the trace is over weak isospin and h.c.\ denotes the Hermitian conjugate. These operators modify $W^+W^-\to\gamma\gamma$ through interactions that grow with energy~\cite{Almeida:2020vto,Yang:2022nfa}.

Existing LHC measurements already constrain several of these coefficients. Representative experimental limits, shown for comparison rather than imposed as priors, are summarized in Table~\ref{tab:explimits_lhc_old}.

\begin{table}[ht]
\begin{center}
\begin{tabular}{c|c||c|c}
\hline
 coefficient & constraint & coefficient & constraint \\
\hline
 $f_{M_0}/\Lambda ^4~({\rm TeV^{-4}})$ & $[-0.69,0.69]$~\cite{wvzvexp} & $f_{T_0}/\Lambda ^4~({\rm TeV^{-4}})$ & $[-0.12,0.11]$~\cite{wvzvexp} \\
 $f_{M_1}/\Lambda ^4~({\rm TeV^{-4}})$ & $[-2.0,2.0]$~\cite{wvzvexp} & $f_{T_1}/\Lambda ^4~({\rm TeV^{-4}})$ & $[-0.12,0.13]$~\cite{wvzvexp} \\
 $f_{M_2}/\Lambda ^4~({\rm TeV^{-4}})$ & $[-1.9,1.9]$~\cite{CMS:2022yrl} & $f_{T_2}/\Lambda ^4~({\rm TeV^{-4}})$ & $[-0.28,0.28]$~\cite{wvzvexp} \\
 $f_{M_3}/\Lambda ^4~({\rm TeV^{-4}})$ & $[-2.7,2.7]$~\cite{CMS:2022yrl} & $f_{T_5}/\Lambda ^4~({\rm TeV^{-4}})$ & $[-0.31,0.33]$~\cite{CMS:2022yrl} \\
 $f_{M_4}/\Lambda ^4~({\rm TeV^{-4}})$ & $[-3.7,3.6]$~\cite{CMS:2022yrl} & $f_{T_6}/\Lambda ^4~({\rm TeV^{-4}})$ & $[-0.25,0.27]$~\cite{CMS:2022yrl} \\
 $f_{M_5}/\Lambda ^4~({\rm TeV^{-4}})$ & $[-3.9,3.9]$~\cite{CMS:2022yrl} & $f_{T_7}/\Lambda ^4~({\rm TeV^{-4}})$ & $[-0.67,0.73]$~\cite{CMS:2022yrl} \\
 $f_{M_7}/\Lambda ^4~({\rm TeV^{-4}})$ & $[-3.4,3.4]$~\cite{wvzvexp} & ~ & ~ \\
\hline
\end{tabular}
\end{center}
\caption{Experimentally bounded ranges of representative $f_{M_i}$ and $f_{T_i}$ operator coefficients obtained at the LHC at the 95\% confidence level.}
\label{tab:explimits_lhc_old}
\end{table}

\subsection{Partial-wave unitarity and existing experimental bounds}\label{sec2.3}

The energy growth of the dimension-eight amplitudes limits the range of subprocess energies for which the perturbative EFT prediction can be used~\cite{Brivio2019SMEFT,Eboli:2016kko,Almeida:2020vto,Chen:2025nlof}. At a fixed collider energy, the invariant mass of the scattering system varies from event to event. It is therefore useful to express a partial-wave bound as an upper limit on this invariant mass for each trial coefficient~\cite{wastudy,Yang:2021scale}.

This prescription restricts the phase space used for the comparison with the SM. It does not modify the amplitudes through a form factor or a unitarization scheme~\cite{ssww,vbs1}.

For the partial-wave analysis we use the inverse reaction $\gamma_{\lambda_1}\gamma_{\lambda_2}\to W^-_{\lambda_3}W^+_{\lambda_4}$, following Ref.~\cite{Yang:2021scale}. At subprocess energy $\sqrt{\hat s}$, the helicity amplitude $\mathcal M$ has the partial-wave expansion
\begin{equation}
\mathcal{M}=8\pi\sum_J(2J+1)\sqrt{1+\delta_{\lambda_1\lambda_2}}\,e^{i(\lambda-\lambda')\phi}d^J_{\lambda\lambda'}(\theta)T^J,
\label{eq:pw_expand}
\end{equation}
Here $\lambda_{1,2}=\pm1$ label the two transverse polarizations of the on-shell photons, while $\lambda_{3,4}=\pm1,0$ label the transverse and longitudinal $W$ polarizations. In the two-photon center-of-mass frame, $(\theta,\phi)$ specify the $W^-$ direction relative to the first photon. We write $T^J$ for the partial amplitude of total angular momentum $J$ and $\delta$ for the Kronecker delta. The helicity differences are $\lambda=\lambda_1-\lambda_2$ and $\lambda'=\lambda_3-\lambda_4$; $d^J_{\lambda\lambda'}$ is the Wigner rotation matrix element. The partial-wave condition is
\begin{equation}
 |T^J|\le 2 .
\label{eq:unitarity_condition}
\end{equation}
If a Wilson coefficient violates this condition in the energy region of interest, the EFT description is no longer self-consistent for that parameter point. 
Table~\ref{tab.Helicity} uses the helicity ordering $(\gamma,\gamma,W^-,W^+)$. In particular, $\mathcal{M}_{++00}$ and $\mathcal{M}_{+-00}$ describe two longitudinal $W$ bosons. The five couplings $\alpha_0,\ldots,\alpha_4$ of the $WW\gamma\gamma$ vertex in Eqs.~(2.2) and (2.3) of Ref.~\cite{Yang:2021scale} are, in our notation,
\[
\begin{aligned}
 \alpha_0&=\frac{e^2v^2}{8}\left(C_{M_0}+\frac{c_W}{s_W}C_{M_4}+2\frac{c_W^2}{s_W^2}C_{M_2}\right),\\
 \alpha_1&=\frac{e^2v^2}{8}\left(\tfrac12 C_{M_7}+2\frac{c_W}{s_W}C_{M_5}-C_{M_1}-2\frac{c_W^2}{s_W^2}C_{M_3}\right),\\
 (\alpha_2,\alpha_3,\alpha_4)&=s_W^2(C_{T_0},C_{T_2},C_{T_1})+c_W^2(C_{T_5},C_{T_7},C_{T_6}).
\end{aligned}
\]
Here $e$ is the electromagnetic coupling, $v$ the Higgs vacuum expectation value, and $s_W=\sin\theta_W$, $c_W=\cos\theta_W$ the sine and cosine of the weak mixing angle.

\begin{table}[ht]
\centering
\caption{Leading high-energy terms for $\gamma\gamma\to W^-W^+$ in the conventions of Ref.~\cite{Yang:2021scale}. The last two indices refer to the $W$ bosons of mass $M_W$. The $\mathcal O$ terms indicate powers of $\hat s$ in the high-energy limit.}
\label{tab.Helicity}
\begin{tabular}{c|ccccc}
\hline
Amplitude & $\alpha _0$ & $\alpha _1$ & $\alpha _2$ & $\alpha _3$ & $\alpha _4$ \\
\hline
$\mathcal{M}_{++++}$ & $\mathcal{O}(\hat{s})$ & $\mathcal{O}(\hat{s})$ & $2\alpha _2 \hat{s}^2$ & $\frac{1}{2}\alpha _3 \hat{s}^2$ & $\mathcal{O}(\hat{s}^0)$ \\
$\mathcal{M}_{++--}$ & $\mathcal{O}(\hat{s})$ & $\mathcal{O}(\hat{s})$ & $2\alpha _2 \hat{s}^2$ & $\frac{1}{2}\alpha _3 \hat{s}^2$ & $\frac{1}{4}\alpha _4 \hat{s}^2 \left(\cos(2\theta)+3\right)$ \\
$\mathcal{M}_{++00}$ & $\alpha _0\frac{\hat{s}^2}{M_W^2}$ & $\frac{1}{4}\alpha _1\frac{\hat{s}^2}{M_W^2}$ & $\mathcal{O}(\hat{s})$ & $\mathcal{O}(\hat{s})$ & $\mathcal{O}(\hat{s})$ \\
$\mathcal{M}_{+-+-}$ & $\mathcal{O}(\hat{s}^0)$ & $\mathcal{O}(\hat{s})$ & $\mathcal{O}(\hat{s}^0)$ & $\frac{1}{2}e^{2i\phi}\alpha _3 \hat{s}^2\cos^4(\frac{\theta}{2})$ & $\alpha _4 e^{2i\phi}\hat{s}^2\cos^4(\frac{\theta}{2})$ \\
$\mathcal{M}_{+--+}$ & $\mathcal{O}(\hat{s}^0)$ & $\mathcal{O}(\hat{s})$ & $\mathcal{O}(\hat{s}^0)$ & $\frac{1}{2}e^{-2i\phi}\alpha _3\hat{s}^2\sin^4(\frac{\theta}{2})$ & $\alpha _4e^{-2i\phi}\hat{s}^2\sin^4(\frac{\theta}{2})$ \\
$\mathcal{M}_{+-00}$ & $\mathcal{O}(\hat{s}^0)$ & $\frac{e^{2i\phi}\alpha _1 \hat{s}^2 \sin ^2(\theta)}{8 M_W^2}$ & $\mathcal{O}(\hat{s}^0)$ & $\mathcal{O}(\hat{s})$ & $\mathcal{O}(\hat{s})$ \\
\hline
\end{tabular}

\end{table}

For one nonzero coefficient at a time, the bounds are
\begin{equation}
\begin{aligned}
\left|\frac{f_{M_0}}{\Lambda^4}\right|&\le\frac{128\sqrt{2}\pi M_W^2}{\hat{s}^{2}e^2v^2},&
\left|\frac{f_{M_1}}{\Lambda^4}\right|&\le\frac{512\sqrt{2}\pi M_W^2}{\hat{s}^{2}e^2v^2},\\
\left|\frac{f_{M_2}}{\Lambda^4}\right|&\le\frac{64\sqrt{2}\pi M_W^2s_W^2}{\hat{s}^{2}e^2v^2c_W^2},&
\left|\frac{f_{M_3}}{\Lambda^4}\right|&\le\frac{256\sqrt{2}\pi M_W^2s_W^2}{\hat{s}^{2}e^2v^2c_W^2},\\
\left|\frac{f_{M_4}}{\Lambda^4}\right|&\le\frac{128\sqrt{2}\pi M_W^2s_W}{\hat{s}^{2}e^2v^2c_W},&
\left|\frac{f_{M_5}}{\Lambda^4}\right|&\le\frac{256\sqrt{2}\pi M_W^2s_W}{\hat{s}^{2}e^2v^2c_W},\\
\left|\frac{f_{M_7}}{\Lambda^4}\right|&\le\frac{1024\sqrt{2}\pi M_W^2}{\hat{s}^{2}e^2v^2}.
\end{aligned}
\label{eq:M_unitarity_bounds}
\end{equation}
\begin{equation}
\begin{aligned}
\left|\frac{f_{T_0}}{\Lambda^4}\right|&\le\frac{8\sqrt{2}\pi}{\hat{s}^{2}s_W^2},&
\left|\frac{f_{T_1}}{\Lambda^4}\right|&\le\frac{24\sqrt{2}\pi}{\hat{s}^{2}s_W^2},&
\left|\frac{f_{T_2}}{\Lambda^4}\right|&\le\frac{32\sqrt{2}\pi}{\hat{s}^{2}s_W^2},\\
\left|\frac{f_{T_5}}{\Lambda^4}\right|&\le\frac{8\sqrt{2}\pi}{\hat{s}^{2}c_W^2},&
\left|\frac{f_{T_6}}{\Lambda^4}\right|&\le\frac{24\sqrt{2}\pi}{\hat{s}^{2}c_W^2},&
\left|\frac{f_{T_7}}{\Lambda^4}\right|&\le\frac{32\sqrt{2}\pi}{\hat{s}^{2}c_W^2}.
\end{aligned}
\label{eq:T_unitarity_bounds}
\end{equation}
Each bound takes the form $|C_i|\le U_i/\hat{s}^2$ with $U_i$ dimensionless. Table~\ref{tab:unitarity_bounds} gives $U_i/s^2$ at $\hat{s}=s$. Below this coefficient magnitude the entire subprocess energy range satisfies the bound. Larger values of $|C_i|$ still allow events at lower energies.

For $C_i\ne0$, we solve for the maximum $WW\to\gamma\gamma$ center-of-mass energy. Since $M_{\gamma\gamma}=\sqrt{\hat{s}}$ at Born level in this subprocess, we use the reconstructed diphoton mass to impose the bound event by event~\cite{wastudy,Yang:2021scale},
\begin{equation}
  \sqrt{\hat{s}_{\max,i}(C_i)}=\left(\frac{U_i}{|C_i|}\right)^{1/4},\qquad
  M_{\gamma\gamma}\leq \sqrt{\hat{s}_{\max,i}(C_i)} .
  \label{eq:matching}
\end{equation}
Detector resolution can move events across the boundary. This prescription applies to the $WW$ subprocess. The triboson amplitudes and the validity of the EFT expansion require separate checks. Our scan extends beyond the values in Tables~\ref{tab:explimits_lhc_old} and~\ref{tab:unitarity_bounds}.

\begin{table}[!htbp]
\caption{Upper bounds $U_i/s^2$ on $|C_i|$ in $\mathrm{TeV}^{-4}$ for $\sqrt{\hat{s}}=\sqrt{s}$. }
\centering
\begin{tabular}{c|rr||c|rr}\hline
$i$ & 3 TeV & 10 TeV & $i$ & 3 TeV & 10 TeV \\ \hline
\rowinput tables/unitarity.tex 
\hline\end{tabular}

\label{tab:unitarity_bounds}
\end{table}

\section{Phenomenology of \texorpdfstring{$WW\gamma\gamma$}{WW gamma gamma} aQGCs at muon colliders}\label{sec3}

\subsection{The \texorpdfstring{$\mu^+\mu^-\to\nu\bar{\nu}\gamma\gamma$}{diphoton and missing energy} process}\label{sec3.1}

At a muon collider, the final state $\mu^+\mu^-\to\nu\bar{\nu}\gamma\gamma$ receives contributions from both triboson production and vector-boson scattering,
\begin{align}
&\mu^+\mu^-\to \gamma\gamma Z\,,\qquad Z\to\nu\bar{\nu}, \nonumber\\
&\mu^+\mu^-\to \gamma\gamma\nu\bar{\nu}\quad \text{through VBS topologies}.
\end{align}
The first topology is an annihilation process, whereas the second is enhanced at high energy by weak-gauge-boson radiation from the initial muons.

\begin{figure}[ht]
\centering
\includegraphics[width=0.8\textwidth]{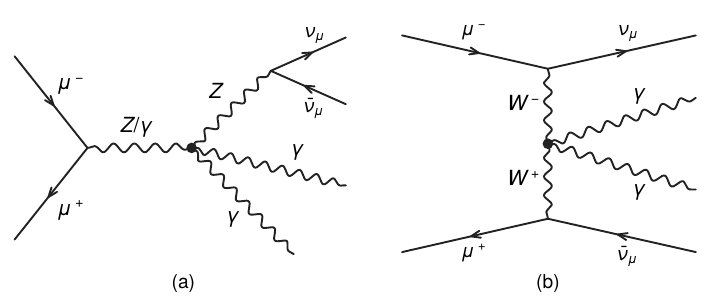}
\caption{Representative diagrams for $\mu^+\mu^-\to\nu_\mu\bar\nu_\mu\gamma\gamma$: (a) triboson production and (b) vector-boson scattering. The filled dots denote quartic gauge vertices.}
\label{fig:feynman}
\end{figure}

Both mechanisms lead to the same observable final state (Fig.~\ref{fig:feynman}). The analysis does not assign individual events to production topologies.

Above threshold, the ratio of the SM cross sections for vector-boson fusion (VBF) and annihilation (ann) scales approximately as~\cite{muoncollider3}
\begin{align}
\frac{\sigma_{\rm VBF}^{\rm SM}}{\sigma_{\rm ann}^{\rm SM}} \propto \alpha_W^2 \frac{s}{m_V^2} \log^3 \frac{s}{m_V^2}\,.
\end{align}
Here $\alpha_W=e^2/(4\pi s_W^2)$ is the weak coupling parameter and $m_V$ is the mass scale of the radiated weak bosons. Two logarithms are collinear and one is soft. For a state $X$ of mass $m_X$ beyond the SM (BSM), the corresponding scaling is
\begin{equation}
\begin{split}
\frac{\sigma ^{\rm BSM}_{\rm VBF}}{\sigma ^{\rm BSM}_{\rm ann}}\propto \alpha _W^2 \frac{s}{m_X^2}\log^2\left(\frac{s}{m_V^2}\right)\log \left(\frac{s}{m_X^2}\right)\;.
\end{split}
\label{eq:BSMrate}
\end{equation}
Thus, when $\sqrt{s}\gg m_V$, initial-state radiation of electroweak gauge bosons makes VBF and VBS topologies increasingly important.

The VBS contribution can be estimated with the effective vector-boson approximation~\cite{eva1,eva2,eva3},
\begin{equation}
\begin{split}
&\sigma_{\rm VBS} (\mu^+\mu^-\to \bar{\nu}\nu \gamma\gamma)=\sum _{\lambda _1\lambda _2\lambda _3\lambda _4}\int d\xi _1\int d\xi_2 f_{W_{\lambda _1}^-/\mu^-}(\xi _1)f_{W_{\lambda _2}^+/\mu^+}(\xi _2)\sigma _{W_{\lambda _1}^-W_{\lambda _2}^+\to \gamma_{\lambda _3}\gamma_{\lambda _4}}(\hat{s}),\\
&f_{W_{+1}^-/\mu _L^-}(\xi)=f_{W_{-1}^+/\mu_R^+}(\xi)=\frac{e^2}{8\pi^2s_W^2}\frac{(1-\xi)^2}{2\xi}\log \frac{\mu_f^2}{M_W^2},\\
&f_{W_{-1}^-/\mu _L^-}(\xi)=f_{W_{+1}^+/\mu_R^+}(\xi)=\frac{e^2}{8\pi^2s_W^2}\frac{1}{2\xi}\log \frac{\mu_f^2}{M_W^2},\\
&f_{W_{0}^-/\mu _L^-}(\xi)=f_{W_{0}^+/\mu_R^+}(\xi)=\frac{e^2}{8\pi^2s_W^2}\frac{1-\xi}{\xi},\\
&f_{W_{\lambda}^-/\mu_R^-}=f_{W_{\lambda}^+/\mu_L^+}=0,\;\;\;\;f_{W_{\lambda}^{\pm}/\mu ^{\pm}}=\frac{f_{W_{\lambda}^{\pm}/\mu _L^{\pm}}+f_{W_{\lambda}^{\pm}/\mu _R^{\pm}}}{2}.
\end{split}
\label{eq.feynmanVBS}
\end{equation}
Here $f_{W_\lambda/\mu}(\xi)$ is the distribution of a $W$ of helicity $\lambda$ carrying momentum fraction $\xi$ of its parent muon. In this reaction $\lambda_{1,2}$ label the incoming $W$ bosons and $\lambda_{3,4}$ the outgoing photons. The labels $L,R$ denote left- and right-handed beams. Here $\sqrt{\hat{s}}=\sqrt{\xi_1\xi_2 s}$ is the partonic center-of-mass energy for $W^+W^-\to\gamma\gamma$, and the factorization scale is set to $\mu_f=\sqrt{\hat{s}}/4$~\cite{eva3}. The triboson contribution shown in Fig.~\ref{fig:feynman} is estimated as $\sigma(\mu^+\mu^-\to Z\gamma\gamma)\times {\rm Br}(Z\to\nu\bar{\nu})$, with an invisible branching fraction ${\rm Br}(Z\to\nu\bar{\nu})=20\%$~\cite{pdg}.

\begin{figure}[htbp]\centering
\includegraphics[width=0.78\textwidth]{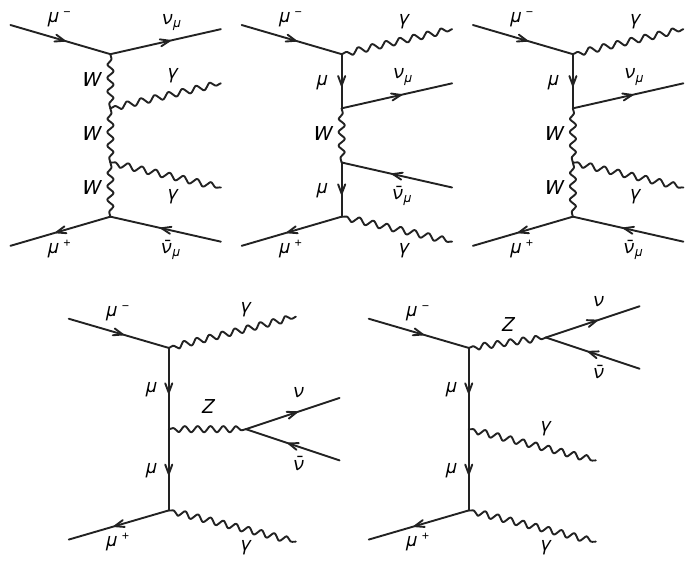}
\caption{Representative SM diagrams for $\mu^+\mu^-\to\gamma\gamma\nu\bar{\nu}$. Internal $W$ and muon lines are labeled by species; the arrows indicate fermion flow.}
\label{fig:BGfeynman}
\end{figure}

For illustration, taking $\mathcal{O}_{T_5}$ as a representative operator, the leading high-energy contributions are
\begin{equation}
\begin{split}
&\sigma_{\rm VBS}=\frac{e^4 f_{T_5}^2 s^3 \left(1-s_W^2\right)^2 \left[20 \log \left(\frac{s}{16 M_W^2}\right) \left(30 \log \left(\frac{s}{16 M_W^2}\right)-67\right)+943\right]}{110592000 \pi ^5 \Lambda ^8 s_W^4}\;,\\
&\sigma_{\rm Tri-boson}=\frac{e^2 f_{T_5}^2 s^3 \left(48 s_W^8-64 s_W^6+40 s_W^4-12 s_W^2+3\right)}{138240 \pi ^3 \Lambda ^8 s_W^2 \left(1-s_W^2\right)}\times {\rm Br}(Z\to \nu\bar{\nu})\;.
\end{split}
\end{equation}
These estimates illustrate the energy growth but are not used for event normalization. The simulated final state includes both topologies and their interference. Figure~\ref{fig:BGfeynman} shows examples of irreducible SM contributions.

\subsection{Simulated samples and conventional selection}\label{sec3.2}

We assume unpolarized beams and integrated luminosities $\mathcal L$ of $1~\mathrm{ab}^{-1}$ at $3~\mathrm{TeV}$ and $10~\mathrm{ab}^{-1}$ at $10~\mathrm{TeV}$. We simulate the irreducible final state, summing over all three neutrino flavours. We do not include photon fakes, beam-induced backgrounds or a beam-energy spectrum. At generation we require each photon to have transverse momentum $p_T>10~\mathrm{GeV}$ and pseudorapidity $|\eta|<2.5$. The photon separation must satisfy $\Delta R_{\gamma\gamma}=\sqrt{(\Delta\eta)^2+(\Delta\phi)^2}>0.4$, where $\Delta\phi$ is the azimuthal separation about the beam axis.

We use separate Monte Carlo (MC) samples for classifier development and rate calculations:
\begin{itemize}
\item At each energy the development set contains $10^6$ SM events and $10^5$ events for each of the nine signal benchmarks in Table~\ref{tab:flow}. Their labels define the classification task. Since the amplitude-order cards for these benchmarks are not available, we do not use their cross sections to normalize the EFT contributions.
\item We use \texttt{MadGraph5\_aMC@NLO} 3.7.2~\cite{madgraph,feynrules} to generate the independent rate samples at tree level. We pass the events through \texttt{Pythia} 8.317~\cite{pythia} and \texttt{Delphes} 3~\cite{delphes} with a muon-collider detector card.  We use the tower rather than the charged-track energy fraction for neutral particles in the calorimeter. The photon efficiency in the card is 94\% for $|\eta|<0.7$ and 90\% for $0.7\leq |\eta|\leq2.5$ above $2~\mathrm{GeV}$ in energy. This response is common to all coefficients. The ML methods are applied with the help of \texttt{MLAnalysis}~\cite{Guo:2023nfu} and \texttt{SMEFT-Pheno-Agent}~\cite{Guo:2026ifi}.
\end{itemize}

\begin{figure}[htbp]\centering
\includegraphics[width=\linewidth]{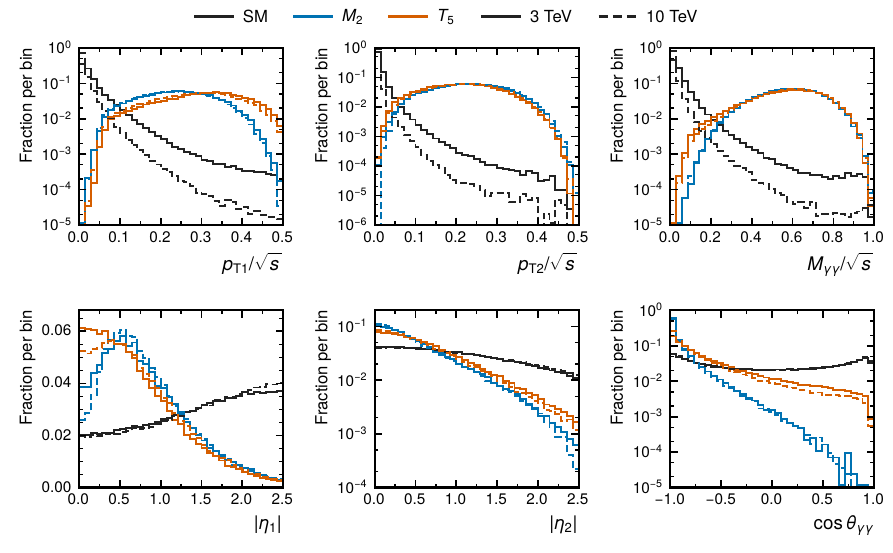}
\caption{Photon observables in the development set after the two-photon requirement. Each distribution is normalized to unit sum, with overflow included in the outer bins. The upper row uses logarithmic vertical scales. The lower right panel shows the three-dimensional opening angle through its cosine, not a distance in the rapidity--azimuth plane.}
\label{fig:shape}\end{figure}

We require at least two reconstructed photons ($N_\gamma\geq 2$). We label the two highest-energy photons by $k=1,2$ in decreasing order of energy $E_k$, with three-momenta $\boldsymbol p_k$, transverse momenta $p_{Tk}$ and pseudorapidities $\eta_k$. Their opening angle $\theta_{\gamma\gamma}$ in the collider frame and invariant mass satisfy
\begin{equation}
 \cos\theta_{\gamma\gamma}=\frac{\boldsymbol{p}_1\cdot\boldsymbol{p}_2}{|\boldsymbol{p}_1||\boldsymbol{p}_2|},\qquad
 M_{\gamma\gamma}^2=2E_1E_2(1-\cos\theta_{\gamma\gamma}).
\end{equation}
The SM sample is concentrated at low transverse momenta and low masses (Fig.~\ref{fig:shape}). We retain the fixed cuts
\begin{align}
 p_{T1}/\sqrt{s}&>0.16\ (0.15),&p_{T2}/\sqrt{s}&>0.02,&\cos\theta_{\gamma\gamma}&<0.25,\nonumber\\
 |\eta_1|&<1,&|\eta_2|&<2,&M_{\gamma\gamma}&>0.5\ (1.5)~\mathrm{TeV},
 \label{eq:cuts}
\end{align}
where the paired values refer to 3 and 10 TeV, respectively, and the other cuts are common. Neither selection requires the neutrino momenta, a reconstruction of the virtual $W$ bosons or a truth label distinguishing scattering from triboson production. Table~\ref{tab:flow} gives the cumulative counts in the development set. To obtain the physical rates we instead weight the independent samples as described below.

\begin{table}[htbp]\centering\small
\setlength{\tabcolsep}{3.6pt}
\begin{tabular}{cr|r|rrrrrr|r}\hline
 & $C_{\rm bench}$ & $N_\gamma\geq 2$ & $p_{T1}$ & $p_{T2}$ & $\cos\theta_{\gamma\gamma}$ & $|\eta_1|$ & $|\eta_2|$ & $M_{\gamma\gamma}$ & Eff. (\%) \\ \hline
\multicolumn{10}{c}{$3~\mathrm{TeV}$}\\ \hline
\rowinput tables/flow3.tex \hline
\multicolumn{10}{c}{$10~\mathrm{TeV}$}\\ \hline
\rowinput tables/flow10.tex \hline
\end{tabular}
\caption{Unweighted event counts in the development set, before splitting and before the coefficient-dependent upper mass cut. $C_{\rm bench}$ is the nominal coefficient of each development sample in $\mathrm{TeV}^{-4}$. The final efficiency (Eff.) is relative to the generated sample size.}
\label{tab:flow}\end{table}

\newpage
\subsection{Common normalization and statistical sensitivity}\label{sec3.3}

Most events generated with loose cuts fail both selections. To resolve interference smaller than the fluctuations in the SM yield, we evaluate the matrix elements at common phase-space points~\cite{Mattelaer:2016rw}. For a fixed operator $i$, let $C\equiv C_i$ be its trial coefficient, with all other coefficients zero. With at most one dimension-eight insertion in the amplitude, the spin-averaged squared matrix element at a partonic phase-space point $x$ (including neutrino flavour) is
\begin{equation}
 F_i(x;C)=F_0(x)+C F_{1i}(x)+C^2 F_{2i}(x),
 \label{eq:matrix}
\end{equation}
where $F_0$ is the SM term, $F_{1i}$ the interference coefficient and $F_{2i}$ the coefficient of the squared dimension-eight contribution. At a fixed reference magnitude $C_{\rm ref}>0$, we write $F_\pm=F_i(x;\pm C_{\rm ref})$ and $F_0=F_i(x;0)$. Then
\[
 F_{1i}=\frac{F_+-F_-}{2C_{\rm ref}},\qquad
 F_{2i}=\frac{F_++F_--2F_0}{2C_{\rm ref}^2}.
\]
We set $C_{\rm ref}=1~\mathrm{TeV}^{-4}$ at 3 TeV and $0.01~\mathrm{TeV}^{-4}$ at 10 TeV. These values set the scale of the differences, not the scan range. We retain the squared dimension-eight amplitude as a signal model, not as a complete EFT prediction through order $\Lambda^{-8}$.

We use two independent batches at each energy. Each batch contains 20\,000 SM events with partonic $M_{\gamma\gamma}>0.06\sqrt{s}$ and 40\,000 SM events in a harder region:
\begin{equation}
 M_{\gamma\gamma}>0.08\sqrt{s},\quad \min(p_{T\gamma})>0.014\sqrt{s},\quad
 \max(p_{T\gamma})>0.11\sqrt{s} .\label{eq:hard}
\end{equation}
Here the minimum and maximum run over the two parton-level photon transverse momenta $p_{T\gamma}$. Each batch also contains 15\,000 events for each of four pure squared terms ($M_2,M_3,T_1,T_7$), with only the baseline generation cuts. These samples populate the hard tails even where the SM density is small. The choice of these four distributions does not restrict which operators can be evaluated in Eq.~\eqref{eq:matrix}. We use the diagram-based integration setting \texttt{sde\_strategy=1} and verify the number of unweighted events in each run.

For sample $j$, let $n_j$ be the generated count, $G_j$ the generating squared matrix element, $H_j$ the indicator of its generation cuts and $\sigma_j$ its integrated cross section with that acceptance. We combine the samples using multiple importance sampling~\cite{Veach:1995}. The flux and phase-space measure are common, so the denominator and the three weights for an event are
\begin{equation}
 D(x)=\sum_j n_j H_j(x)G_j(x)/\sigma_j,\qquad
 (w_0,w_{1i},w_{2i})=\frac{(F_0,F_{1i},F_{2i})}{D(x)} .\label{eq:weights}
\end{equation}
The weights $w_0,w_{1i},w_{2i}$ correspond to the SM, interference and squared terms, respectively. The sum in $D(x)$ includes every sample that can generate the point, not only the one from which it was drawn. The SM weight is independent of $i$. We match each partonic event to its detector record by event order and verify the photon momenta before detector simulation. Only reconstructed quantities enter the selections.

For either selection, let $\mathcal A_{\rm sel}$ denote the events passing that selection before the upper mass cut, and $\mathcal A$ the subset retained at the trial coefficient $C$. The expected count $\mu_i$ has an SM yield $B$, an interference coefficient $b_i$ and a quadratic coefficient $a_i$,
\begin{equation}
 \begin{split}
 \mu_i(C;\mathcal A)&=B(\mathcal A)+b_i(\mathcal A)C+a_i(\mathcal A)C^2,\\
 (B,b_i,a_i)&=\mathcal L\sum_{\mathcal A}(w_0,w_{1i},w_{2i}).
 \end{split}\label{eq:fit}
\end{equation}
At the SM point $C=0$, the dimension-eight amplitude vanishes, so $\mathcal A=\mathcal A_{\rm sel}$ and $\mu_i(0;\mathcal A_{\rm sel})=B(\mathcal A_{\rm sel})$. For each $C\ne0$, we apply Eq.~\eqref{eq:matching} to obtain $\mathcal A$ and evaluate both the full prediction and the SM background on this same subset.

We sum the weights in order of reconstructed mass. Between successive changes of $\mathcal A$ the coefficients in Eq.~\eqref{eq:fit} are constant. For a given $\mathcal A$ the same SM yield enters every operator prediction. We propagate the resulting correlations when testing the predicted rates in Section~\ref{sec4.2}.

\begin{samepage}
For an excess $S=\mu_i(C;\mathcal A)-B(\mathcal A)>0$ and known background $B=B(\mathcal A)$, we use the Asimov approximation to the median discovery significance~\cite{Cowan:2010js}:
\begin{equation}
 \Sstat=\sqrt{2\left[(S+B)\ln(1+S/B)-S\right]}.\label{eq:significance}
\end{equation}
\end{samepage}
The statistical significance $\Sstat$ is in units of Gaussian standard deviations. For each target $n=2,3,5$, we scan $C$ outwards from zero and denote the first solutions of $\Sstat(C)=n$ on the negative and positive sides by $C_-(n)$ and $C_+(n)$, respectively. Both require $S>0$: the signs refer to the coefficient, not the excess. These thresholds do not define a confidence interval or test for an intervening deficit. These nominal thresholds assume a known background. Section~\ref{sec:profile} relaxes this assumption for the background normalization.

\section{Gradient-boosted selection and comparison}\label{sec4}
\subsection{Training and validation}\label{sec4.1}

We train one binary classifier per energy on all nine signal benchmarks. We apply it without retraining to all thirteen operators, including $M_0,M_1,M_5,M_7$, which are absent from the training sample. Gradient boosting~\cite{Friedman:2001} adds trees sequentially to reduce the binary log loss. We use the histogram implementation in \textsc{scikit-learn}~\cite{Pedregosa:2011}. The input vector $\boldsymbol u$ consists of six reconstructed quantities:
\begin{equation}
 \boldsymbol{u}=(p_{T1},p_{T2},|\eta_1|,|\eta_2|,M_{\gamma\gamma},\cos\theta_{\gamma\gamma}).
\end{equation}
The classifier replaces, rather than follows, the rectangular selection. We require $M_{\gamma\gamma}>0.1\sqrt{s}$ in the classifier branch, a looser preselection than the lower mass bound in Eq.~\eqref{eq:cuts}. Events below it fail the classifier selection. The upper mass requirement is applied separately to both methods. No coefficient, event weight or simulation identifier enters the classifier.

We randomly split each separate sample after photon preselection into training, validation and test subsets in proportions $50{:}25{:}25$, using seeds $20261215$ and $20261222$ for the two energies. The training weights give the two classes equal total weight and equal shares to the nine signal components. We use 100 trees, at most 15 leaves per tree, at least 100 training examples per leaf, learning rate 0.1 and a quadratic ($L_2$) penalty of strength 1 on leaf values, without early stopping. We use version 1.9.0 with random state 42. The raw additive score is used for ranking, not as a calibrated probability.

On the validation subset we scan lower thresholds $t$ on the raw BDT score from $-4$ to 12 in steps of 0.05, requiring at least 25 surviving SM events. We maximize Eq.~\eqref{eq:significance} with the SM yield estimated from the validation fraction (inclusive reference rates $90.74$ and $108.72~\mathrm{fb}$) and a reference excess $S_{\rm val}(t)=50\bar\epsilon(t)$ in place of $S$, where $\bar\epsilon$ is the average of the nine efficiencies relative to photon preselection. The 50 events define a common optimization scale, not the predicted signal in the rate calculation. The resulting requirements are score $\geq4.05$ at $3~\mathrm{TeV}$ and $\geq4.25$ at $10~\mathrm{TeV}$, retaining 87 and 26 validation background events. The latter optimum is close to the minimum-count requirement. We freeze the models and thresholds before evaluating the test subsets and the independent rate samples.

\begin{figure}[htbp]\centering
\includegraphics[width=\linewidth]{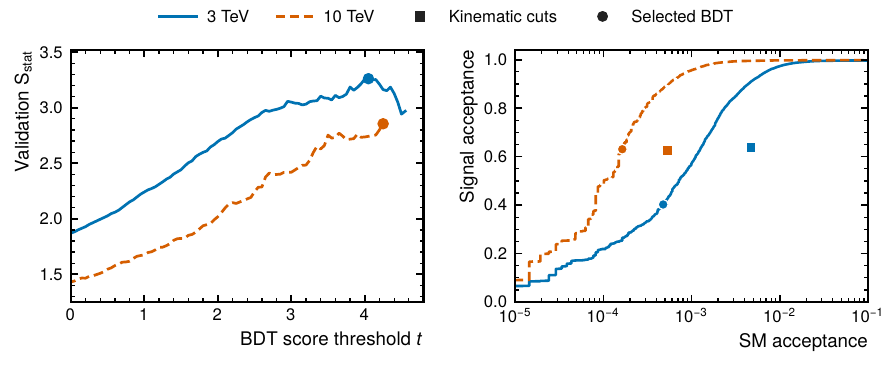}
\caption{Left: $\Sstat$ evaluated with the reference excess $S_{\rm val}(t)$ on the positive part of the accepted threshold grid. Dots mark the chosen thresholds. Right: test-sample receiver operating characteristics in the low-background region. The signal acceptance pools all nine test samples. Symbols compare the fixed cuts and the chosen BDT thresholds before the upper mass requirement.}
\label{fig:validation}\end{figure}

\begin{table}[htbp]\centering\small
\begin{tabular}{c|rrr|rrr}\hline
&\multicolumn{3}{c|}{3 TeV}&\multicolumn{3}{c}{10 TeV}\\
Sample & Test & Cuts & BDT & Test & Cuts & BDT\\\hline
\rowinput tables/test.tex \hline
\end{tabular}
\caption{Held-out counts after photon preselection (Test) and after either selection. Neither the training nor the validation events are included.}
\label{tab:test}\end{table}

Figure~\ref{fig:validation} and Table~\ref{tab:test} show how the selections differ. At $3~\mathrm{TeV}$, replacing the cuts with the BDT retains $11462/13774$ as many $M_2$ events but only $99/979$ as many background events. The cost in signal efficiency is greater for $T_1$, for which the corresponding signal ratio is $6266/12827$. At $10~\mathrm{TeV}$ the BDT accepts slightly more $M_2$ events than the cuts while reducing the background count from 111 to 34. The independent rate samples test whether this pattern persists outside the development set.

\subsection{Independent rate checks and interference}\label{sec4.2}

The SM yields from Eq.~\eqref{eq:fit} before the upper mass cut are $407.9\pm3.1$ (cuts) and $34.25\pm0.38$ (BDT) at 3 TeV, and $751.4\pm5.9$ and $160.0\pm1.6$ at 10 TeV. The errors describe MC precision. The effective SM counts $(\sum w_0)^2/\sum w_0^2$ exceed 7500 for all four selections. In contrast, scaling the unweighted SM counts in Table~\ref{tab:flow} would give only 363 and 459 events after cuts at the two energies. At 10 TeV about 249 of the 293 events by which the two predictions differ come from $M_{\gamma\gamma}\leq 5~\mathrm{TeV}$. The discrepancy therefore cannot be attributed to a veto at the upper kinematic endpoint. We use the inclusive samples for classifier development, not for the projected rates.

\newcommand{\scanBDTChi}{38.1}
\newcommand{\scanCutsChi}{30.7}
\newcommand{\scanInside}{41}
\newcommand{\scanMaxPull}{2.33}
\newcommand{\scanPrecision}{7.02}
\newcommand{\scanFiveObs}{30.7}
\newcommand{\scanFiveErr}{5.7}
\newcommand{\scanFivePred}{31.7}
\newcommand{\scanSevenObs}{29.1}
\newcommand{\scanSevenErr}{1.8}
\newcommand{\scanSevenPred}{27.0}

We first evaluate $B,b_i,a_i$ independently in the two batches. Before the upper mass cut, the largest difference is 1.93 times the combined MC error. The differences are correlated across operators.

We then test the weighted predictions against direct simulations, without using the latter to fit the curves or choose a BDT threshold. For $T_5$ and $T_1$ at 3 TeV and $T_7$ and $T_2$ at 10 TeV, we generate five pairs of opposite coefficients and an independent SM sample per scan. Each point has 20\,000 events and a separate random seed. At nonzero coefficients we generate the SM and anomalous amplitudes together. For each direct sample we multiply its generated cross section by the fraction passing the reconstructed selection and propagate the binomial and integration errors in quadrature. We also check three benchmarks outside these scans ($M_5,T_0$ at 3 TeV and $M_2$ at 10 TeV). We apply Eq.~\eqref{eq:hard} at parton level to both sides of this comparison. No event passing either reconstructed selection in the combined rate samples lies outside this region. The denominator in Eq.~\eqref{eq:weights} still includes all generation regions.

\begin{table}[htbp]\centering\small
\setlength{\tabcolsep}{4.5pt}
\begin{tabular}{ccr|rr|rr}\hline
&&&\multicolumn{2}{c|}{Cuts}&\multicolumn{2}{c}{BDT}\\
$\sqrt{s}$ & $i$ & $C_i$ & Direct & Weighted & Direct & Weighted \\\hline
\rowinput tables/closure.tex \hline
\end{tabular}
\caption{Selected cross sections in ab for one sign pair from each scan in Fig.~\ref{fig:scans} and three additional benchmarks. Energies are in TeV and coefficients in $\mathrm{TeV}^{-4}$. The MC errors include finite sample sizes and numerical integration.}
\label{tab:diag}\end{table}

For each pair of opposite coefficients $C_i=\pm c$, let $c=|C_i|>0$. Unlike the fixed $C_{\rm ref}$ in Section~\ref{sec3.3}, $c$ varies between pairs. With no active upper mass cut in these scans, the SM and quadratic terms cancel in the difference of the selected cross sections $\sigma_i(C)=\mu_i(C;\mathcal A_{\rm sel})/\mathcal L$:
\begin{equation}
 \sigma_i(+c)-\sigma_i(-c)=2c\,b_i(\mathcal A_{\rm sel})/\mathcal L .
 \label{eq:scanodd}
\end{equation}
For example, the $T_5$ pair at $c=0.10~\mathrm{TeV}^{-4}$ in Table~\ref{tab:diag} gives a BDT cross-section difference of $(\scanFiveObs\pm\scanFiveErr)~\mathrm{ab}$ in the direct samples, compared with $\scanFivePred~\mathrm{ab}$ from the weights. For $T_7$ at $c=0.0036~\mathrm{TeV}^{-4}$ the corresponding values are $(\scanSevenObs\pm\scanSevenErr)~\mathrm{ab}$ and $\scanSevenPred~\mathrm{ab}$. We use both signs to test the calculation before imposing the theoretical conditions of Section~\ref{sec:positivity}.

\begin{figure}[htbp]\centering
\includegraphics[width=.98\linewidth]{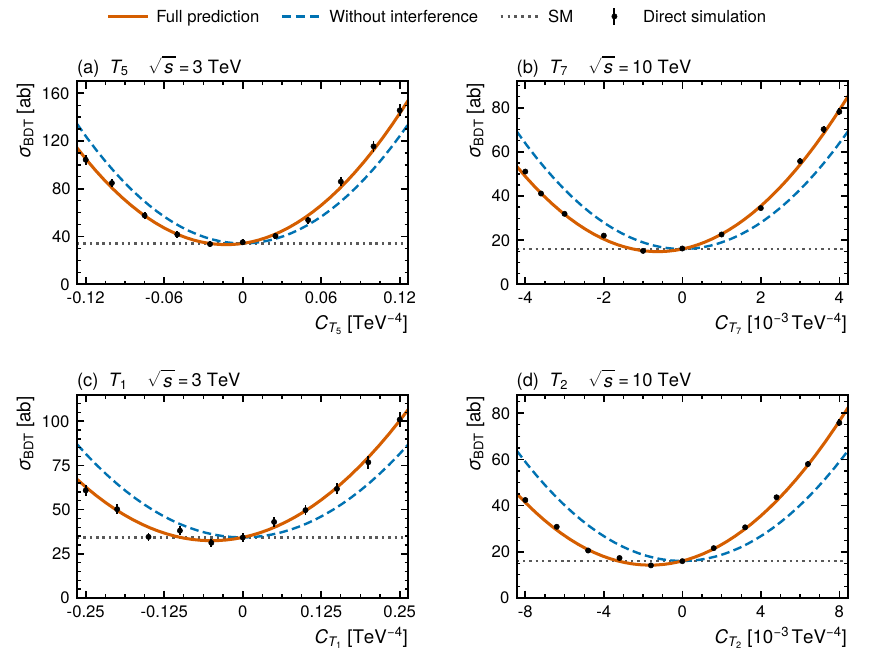}
\caption{BDT-selected cross sections $\sigma_{\rm BDT}$ at 3 TeV (left) and 10 TeV (right). Points show independent simulations with MC errors. Solid curves give $\mu_i/\mathcal L$ from Eq.~\eqref{eq:fit}, dashed curves omit interference and dotted lines show the SM prediction.}
\label{fig:scans}\end{figure}

The direct cross sections in Fig.~\ref{fig:scans} have relative MC errors of at most $\scanPrecision\%$. When we combine direct and weighted MC errors in quadrature, $\scanInside$ of the 44 points agree with the prediction within two standard deviations. At 3 TeV and $C_{T_1}=-0.15~\mathrm{TeV}^{-4}$ the direct result lies $\scanMaxPull$ standard deviations below the prediction, the largest deviation.

For the vector $\Delta$ of 44 differences (direct minus weighted), we compute $\chi^2=\Delta^{\rm T}V^{-1}\Delta$. The covariance matrix $V$ includes the independent direct variances and the full covariance of the weighted predictions from shared events and sample normalizations. No parameters are fitted to these points. Both selections agree with the predictions: $\chi^2=\scanBDTChi$ for the BDT and $\chi^2=\scanCutsChi$ for the cuts, each with 44 degrees of freedom. We do not combine the tests because they use the same events. This comparison tests the extraction and normalization of the three terms, not modelling uncertainties common to both simulations.
\FloatBarrier

\subsection{Sensitivity to individual coefficients}\label{sec4.3}

Tables~\ref{tab:endpoints3} and \ref{tab:endpoints10} give the thresholds before imposing positivity (Section~\ref{sec:positivity}). At $\Sstat=n$ we define their separation $D_n$ and its percentage reduction $R_n$ relative to fixed cuts:
\begin{equation}
 D_n=C_+(n)-C_-(n),\qquad R_n=100\left(1-\frac{D_n^{\rm BDT}}{D_n^{\rm cuts}}\right)\% .
\end{equation}
We estimate the MC variance of the weighted sums within each generation sample, including records that fail the selection as zeros. We propagate this variance through the crossing equation to first order, retaining the correlations between signs and between the two selections on the same events. We also vary the normalization of each sample in Eq.~\eqref{eq:weights} to first order using its integration error, treating these errors as independent. The quoted uncertainties do not cover retraining, detector modelling or theoretical systematics.

\begin{table}[htbp]\centering\small
\setlength{\tabcolsep}{4pt}
\begin{tabular}{cl|rr|rr|rr|c}\hline
&&\multicolumn{2}{c|}{$\Sstat=2$}&\multicolumn{2}{c|}{$\Sstat=3$}&\multicolumn{2}{c|}{$\Sstat=5$}&\\
$i$ & Method & $C_-$ & $C_+$ & $C_-$ & $C_+$ & $C_-$ & $C_+$ & $R_2$ (\%) \\\hline
\rowinput tables/endpoints3.tex \hline
\end{tabular}
\caption{Excess thresholds including interference at $3~\mathrm{TeV}$ and $1~\mathrm{ab}^{-1}$, in $\mathrm{TeV}^{-4}$. Errors on $R_2$ are MC standard deviations in percentage points.}
\label{tab:endpoints3}\end{table}

\begin{table}[htbp]\centering\small
\setlength{\tabcolsep}{4pt}
\begin{tabular}{cl|rr|rr|rr|c}\hline
&&\multicolumn{2}{c|}{$\Sstat=2$}&\multicolumn{2}{c|}{$\Sstat=3$}&\multicolumn{2}{c|}{$\Sstat=5$}&\\
$i$ & Method & $C_-$ & $C_+$ & $C_-$ & $C_+$ & $C_-$ & $C_+$ & $R_2$ (\%) \\\hline
\rowinput tables/endpoints10.tex \hline
\end{tabular}
\caption{Excess thresholds including interference at $10~\mathrm{TeV}$ and $10~\mathrm{ab}^{-1}$, in $10^{-3}~\mathrm{TeV}^{-4}$. Errors on $R_2$ are MC standard deviations in percentage points.}
\label{tab:endpoints10}\end{table}

\begin{figure}[!htbp]\centering
\includegraphics[width=.98\linewidth]{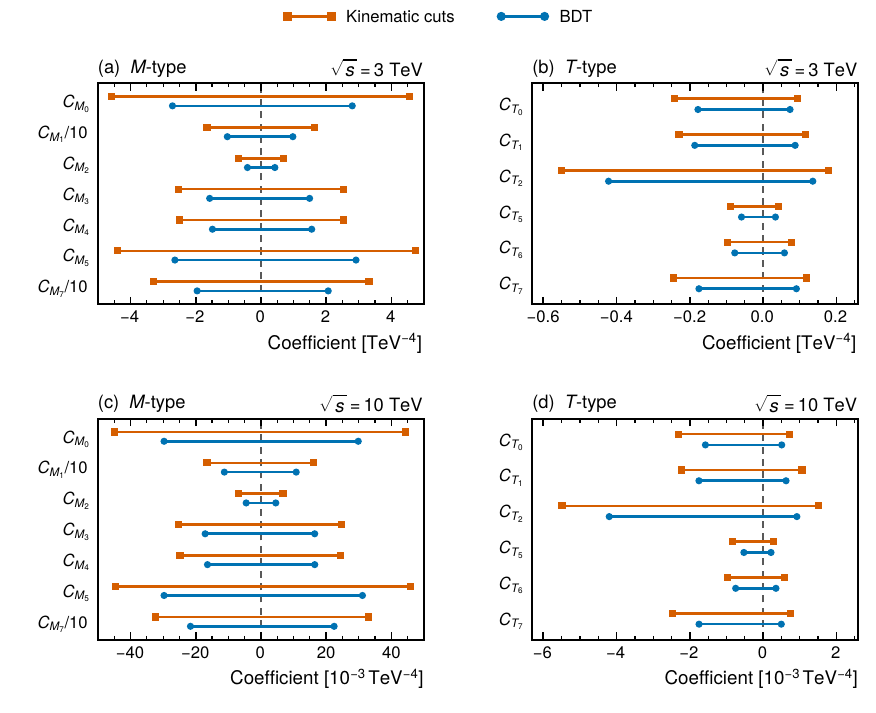}
\caption{First negative and positive coefficient thresholds for an excess with $\Sstat=2$, before imposing positivity. Each segment connects $C_-(2)$ and $C_+(2)$ for the same selection; it is not a confidence interval. The dashed lines mark the SM point. For readability, the $M_1$ and $M_7$ rows show the coefficients divided by ten. The lower panels use units of $10^{-3}~\mathrm{TeV}^{-4}$.}
\label{fig:paired}\end{figure}

Figure~\ref{fig:paired} shows that the BDT brings both $\Sstat=2$ thresholds closer to zero for every operator at both energies. Tables~\ref{tab:endpoints3} and \ref{tab:endpoints10} give the corresponding reductions $R_2$.

For $M_2$ at 3 TeV, the BDT retains about $83\%$ of the squared contribution selected by the cuts, but only $8.4\%$ of the SM background. The separation $D_2$ decreases from $1.392$ to $0.841~\mathrm{TeV}^{-4}$. At 10 TeV the BDT accepts about $5\%$ more of this squared term and retains $21\%$ of the background. The corresponding decrease in $D_2$ is $33.3\%$. 

For the four operators absent from training ($M_0,M_1,M_5,M_7$), the frozen BDT at each energy reduces $D_2$ by $39.2$--$39.6\%$ at 3 TeV and $32.7$--$33.3\%$ at 10 TeV. This tests whether one selection can serve several related operators, not whether it generalizes to arbitrary new signals. The nearly identical percentage changes for several mixed operators reflect their common photon tensor structures. For example, the $M_0$ and $M_2$ amplitudes in this channel differ by an overall factor, so a one-operator comparison gives the same relative gain. These results cannot separate the corresponding coefficients in a simultaneous fit.

\FloatBarrier
For the nominal projections, the mass requirement in Eq.~\eqref{eq:matching} removes no selected events at the $\Sstat=2$ or $3$ crossings. At $\Sstat=5$ it affects the conventional selection for all seven mixed operators at 10 TeV. For example, at the negative $M_2$ crossing we obtain $\sqrt{\hat{s}_{\max,M_2}}=9.619~\mathrm{TeV}$. We remove events above this mass from both the SM and the full prediction. A restriction on the coefficient based on $\hat{s}=s$ would instead discard the entire point.

\FloatBarrier
The mixed-operator thresholds in Fig.~\ref{fig:paired}(a,c) are nearly symmetric about zero. For the transverse operators in panels (b,d), the negative threshold is farther from zero than the positive one. This asymmetry reflects the interference term in the event yield. When the upper mass cut is inactive, both endpoints correspond to the same positive excess at fixed background. Equation~\eqref{eq:fit} then gives $[C_-(2)+C_+(2)]/2=-b_i/(2a_i)$.

At 10 TeV the $T_7$ thresholds in Fig.~\ref{fig:paired}(d) move from $(-2.473,0.754)$ with cuts to $(-1.749,0.496)$ with the BDT, in units of $10^{-3}~\mathrm{TeV}^{-4}$. Omitting interference in the BDT prediction gives $\pm0.931\times10^{-3}~\mathrm{TeV}^{-4}$ instead. Thus a comparison based only on the squared contribution overstates the sensitivity to negative $C_{T_7}$ and understates it for positive $C_{T_7}$.

\FloatBarrier
\subsection{Interference at threshold and cancellations in the event count}\label{sec:interference}

For fixed acceptance, $a_i>0$ and $b_i\ne 0$, let $C_{\times,i}$ be the nonzero value of $|C|$ at which the two terms in $S=b_i C+a_i C^2$ have equal magnitudes. For one sign they cancel, leaving the count at its SM value. This gives a blind point $C_{\mathrm{blind},i}$ for that selection:
\begin{equation}
 C_{\times,i}=\frac{|b_i|}{a_i},\qquad C_{\mathrm{blind},i}=-\frac{b_i}{a_i}=C_-(2)+C_+(2).
 \label{eq:blind}
\end{equation}
The linear term dominates in magnitude for $0<|C|<C_{\times,i}$. The last equality follows from the common excess at the two crossings. We verify that the mass bound leaves the accepted events unchanged between these crossings, including the cancellation point. For $b_i=0$ there is no nonzero cancellation.

To quantify the role of interference at the positive threshold, we define its signed contribution relative to the net excess,
\begin{equation}
 r_i^+=\left.\frac{b_i C}{b_i C+a_i C^2}\right|_{C=C_+(2)} .
 \label{eq:share}
\end{equation}
The denominator excludes the SM yield. Destructive interference gives a negative ratio. For the mixed operators the absolute value of this ratio after the BDT selection is below $10.5\%$ at 3 TeV and $4.8\%$ at 10 TeV. For the transverse operators it ranges from $24.9\%$ to $67.9\%$ at 3 TeV and from $53.3\%$ to $78.1\%$ at 10 TeV (Table~\ref{tab:interference}). For example, at 10 TeV the positive $T_2$ threshold is $0.921\times10^{-3}~\mathrm{TeV}^{-4}$, well below $C_{\times,T_2}=3.279\times10^{-3}~\mathrm{TeV}^{-4}$. Interference supplies 20.27 of the 25.96 excess events, and the squared amplitude supplies 5.69. This comparison concerns the two terms retained in Eq.~\eqref{eq:matrix}; it does not bound omitted EFT contributions.

\begin{table}[htbp]\centering\small
\setlength{\tabcolsep}{5pt}
\begin{tabular}{c|rr|rr|rr}\hline
&\multicolumn{2}{c|}{BDT $r_i^+$ (\%)}&\multicolumn{2}{c|}{BDT/cuts (\%)}&\multicolumn{2}{c}{$C_{\mathrm{blind},i}$}\\
$i$ & 3 TeV & 10 TeV & $b_i$ & $a_i$ & Cuts & BDT \\\hline
\rowinput tables/interference.tex \hline
\end{tabular}
\caption{Interference at the positive $\Sstat=2$ threshold, ratios of the linear and quadratic coefficients, and nonzero cancellations in the selected counts. The last four columns refer to 10 TeV. Cancellation points are in $10^{-3}~\mathrm{TeV}^{-4}$. Errors are paired MC standard deviations, including the variation of the threshold in $r_i^+$.}
\label{tab:interference}\end{table}

\paragraph{Effect of the selection.}
At 10 TeV we find $B^{\rm BDT}/B^{\rm cuts}=(21.3\pm0.3)\%$. For $T_1$, the corresponding ratios for $b_i$ and $a_i$ are $(97.8\pm0.6)\%$ and $(100.4\pm0.4)\%$. The gain comes mainly from reducing the background. For $T_5$, the BDT gives a similar quadratic contribution but only $54.2\%$ of the interference selected by the cuts. The two selections are not nested, so these ratios are not efficiencies and can exceed unity.

\paragraph{Selection-dependent blind points.}
We use $T_7$ to diagnose the two selections before imposing positivity. At 10 TeV the cancellation moves from $-1.719$ with cuts to $-1.253$ with the BDT, in units of $10^{-3}~\mathrm{TeV}^{-4}$. At the former point the region passing only the cuts loses 25.74 events relative to the SM, while the region passing both selections gains 25.74. The region passing only the BDT loses 1.77 events. The BDT therefore sees an excess of $23.97\pm0.75$ events (MC error) over a background of 160.01, giving $\Sstat=1.85$. The change of selection exposes a distortion hidden in the cut count but does not reach $\Sstat=2$. At the BDT cancellation the cuts give a deficit of $17.38\pm0.44$ events, which our excess test does not count. A joint analysis would have to account for the overlap, for instance by using the three disjoint regions. We do not add the two counts.

\FloatBarrier
\subsection{Sensitivity to background normalization}\label{sec:profile}

To test how the comparison depends on the known-background assumption, we supplement the Poisson count with an independent Gaussian measurement of the background mean $\beta>0$. For the Asimov data the count is $N_A=B+S$ and the auxiliary measurement is $B$ with fixed standard deviation $\sigma_B=\delta_B B$, where $\delta_B$ is the fractional normalization uncertainty. Following the Asimov construction~\cite{Cowan:2010js}, we obtain the profiled significance $\mathcal S_{\rm prof}$ for $S>0$ by fitting the background-only hypothesis:
\begin{equation}
 \mathcal S_{\rm prof}^2=\min_{\beta>0}\left\{2\left[\beta-N_A+N_A\ln\frac{N_A}{\beta}\right]+\frac{(\beta-B)^2}{\sigma_B^2}\right\} .
 \label{eq:profile}
\end{equation}
The minimum occurs at $\widehat\beta_0=[B-\sigma_B^2+\sqrt{(B-\sigma_B^2)^2+4\sigma_B^2 N_A}]/2$. For $\delta_B=0$ we fix $\beta=B$ and recover Eq.~\eqref{eq:significance}. Only the SM normalization varies in the fit; the interference and quadratic terms are held fixed at each trial coefficient.

For each selection separately we repeat the scan with the same cuts or BDT threshold and recompute the upper mass limit at every $C$. We denote the first crossings of $\mathcal S_{\rm prof}\geq n$ by $C_\pm(n;\delta_B)$ and the corresponding percentage reduction in their separation by $R_n(\delta_B)$. The inequality allows for small steps when the upper mass cut removes an MC event. At $\delta_B=10\%$ this cut already removes events at both $n=2$ crossings for all seven mixed operators with fixed cuts at 10 TeV.

\begin{table}[htbp]\centering\small
\begin{tabular}{c|cc|rr|c}\hline
 &\multicolumn{2}{c|}{$R_2(\delta_B)$ (\%)} &\multicolumn{2}{c|}{$T_1$: $C_+(2;\delta_B)$} & $T_6$: BDT \\
 $\delta_B$ (\%) & 3 TeV & 10 TeV & Cuts & BDT & $r_{T_6}^+$ (\%) \\\hline
\rowinput tables/profile.tex \hline
\end{tabular}
\caption{Background normalization test. The ranges span all thirteen operators. The last three columns give the positive $T_1$ thresholds in $10^{-3}~\mathrm{TeV}^{-4}$ and the interference share for $T_6$ evaluated at its own positive BDT threshold, all at 10 TeV.}
\label{tab:profile}\end{table}

Both selections require larger coefficient magnitudes as $\delta_B$ increases (Table~\ref{tab:profile}). For $T_1$ at 10 TeV the positive threshold nearly doubles with cuts but increases by only $42\%$ with the BDT at $\delta_B=10\%$. The larger relative gain reflects the smaller background after the BDT selection, not an improvement in absolute sensitivity. As the threshold moves outward, the quadratic term gains weight. For $T_6$ at 10 TeV the interference share falls from $53.3\%$ to $45.3\%$, so the nominal interference dominance does not persist for all six transverse operators. This test isolates a normalization uncertainty; it does not model detector or theory uncertainties in the photon distributions.
\FloatBarrier

\section{Positivity bounds on anomalous quartic gauge couplings}\label{sec:positivity}

The two signs of a Wilson coefficient need not have the same theoretical status. The partial-wave prescription in Eq.~\eqref{eq:matching} restricts the energy of an event at a given coefficient. Positivity instead restricts the coefficients themselves. It follows from forward \emph{elastic} scattering, not from the sign of the interference in $\mu^+\mu^-\to\nu\bar\nu\gamma\gamma$ or the non-negative squared amplitude in Eq.~\eqref{eq:fit}.

For a Lorentz-invariant, unitary and analytic ultraviolet (UV) completion with crossing symmetry and sufficient high-energy boundedness, a twice-subtracted dispersion relation gives~\cite{Adams:2006pos,positivity1,positivity2,positivity3,Chang:2026pos}
\begin{equation}
 \left.\frac{1}{2}\partial_s^2\widetilde{\mathcal A}_{ab}(s,0)\right|_{s=0}
 =\frac{1}{\pi}\int_{\mu_0^2}^\infty\frac{ds'}{s'^3}
 \left[\mathrm{Im}\,\mathcal A_{ab}(s',0)+\mathrm{Im}\,\mathcal A_{a\bar b}(s',0)\right]\geq 0 .
 \label{eq:dispersion}
\end{equation}
Here $\mathcal A_{ab}(s,t)$ is the elastic amplitude for states $a,b$ of specified polarizations, and $\bar b$ denotes the crossed state. For this elastic process $s$ is the squared center-of-mass energy and $t$ the squared momentum transfer. The integration variable $s'$ is the squared energy on the cut. In the massless matching limit we obtain $\widetilde{\mathcal A}$ by subtracting light poles (including any photon pole) and low-energy cuts below the matching scale $\mu_0$ before taking the forward limit $t\to0$. The optical theorem fixes the sign of each spectral contribution. We work at tree level at order $\Lambda^{-4}$, neglect dimension-six effects and allow saturation. The resulting conditions are necessary for this class of UV completions; satisfying them does not establish that a completion exists.

\subsection{Single-coefficient directions.}
The crossed channel $W^\pm\gamma\to W^\pm\gamma$ probes the same quartic vertex as $W^+W^-\to\gamma\gamma$. We denote the rescaled coefficients of Ref.~\cite{positivity2} by $F^{\rm el}_{M,i}=e^2 f^{\rm ref}_{M,i}$, where $f^{\rm ref}_{M,i}$ are the dimensionless Wilson coefficients in its convention. For a longitudinal $W$, Eq.~(2.40) of that reference gives
\begin{equation}
 -2F^{\rm el}_{M,1}-F^{\rm el}_{M,3}+F^{\rm el}_{M,5}+F^{\rm el}_{M,7}\geq 0 .
\end{equation}
The field strengths in that convention are $ig\widehat W_{\mu\nu}$ and $ig'B_{\mu\nu}/2$ in the notation of Eq.~\eqref{eq.2.2}, where $g=e/s_W$ and $g'=e/c_W$ are the weak and hypercharge gauge couplings. The two factors of $i$ reverse the signs of the mixed coefficients, whereas the four factors leave the transverse signs unchanged. For example, $F^{\rm el}_{M,1}=-s_W^2\Lambda^4 C_{M_1}$. Combining the elastic channels in Table~4 of Ref.~\cite{positivity2} leaves the positive directions of $M_1,M_3,T_0,T_1,T_2,T_6$ and the negative direction of $M_7$. The axes $M_0,M_2,M_4,M_5,T_5,T_7$ intersect this region only at the origin.

\subsection{Why the $M_7$ direction changes.}
The full forward amplitude tensor must admit a common decomposition into intermediate states~\cite{positivity3,Chang:2026pos}. We intersect the cone generated by Eq.~(4.44) of Ref.~\cite{Chang:2026pos} with our coefficient axes, setting all other coefficients and the three auxiliary coordinates to zero. This is a slice, not a projection in which unmeasured coefficients can vary.

To see the effect of this restriction, consider the $(M_1,M_7)$ plane. With all pure scalar and pure gauge coefficients zero, their elastic spectral weights vanish by Eq.~\eqref{eq:dispersion}. Only the scalar--vector generator families $\vec e_{13}(x)$ and $\vec e_{18}(x,y,u)$ of Ref.~\cite{Chang:2026pos} can contribute. Here $x,y,u$ are real parameters labeling rays of the cone. The $M_0$ components of both families are non-positive and proportional to $-x^2$, so $C_{M_0}=0$ requires $x=0$. Vanishing $M_3$ then sets $y=u=0$ in $\vec e_{18}$. We distinguish the cone coordinates of Ref.~\cite{Chang:2026pos} from $F^{\rm el}_{M,i}$ above by writing $(F^{\rm cone}_{M,1},F^{\rm cone}_{M,7})=-\Lambda^4(C_{M_1},4C_{M_7})$. The two generators now give rays proportional to $(1,-2)$ and $(1,1)$ in our convention. Their non-negative combinations span
\begin{equation}
 C_{M_1}\geq 0,\qquad -2C_{M_1}\leq C_{M_7}\leq C_{M_1} .
 \label{eq:poswedge}
\end{equation}
Thus $M_7$ cannot occur alone, but either sign is possible in combination with $M_1$. The other twelve axes retain their elastic classification. In particular, the two-sided $M_2$, $T_5$ and $T_7$ scans in Section~\ref{sec4} test the selections and the treatment of interference, not UV-consistent models with just one nonzero coefficient.

\begin{figure}[htbp]\centering
\includegraphics[width=.94\linewidth]{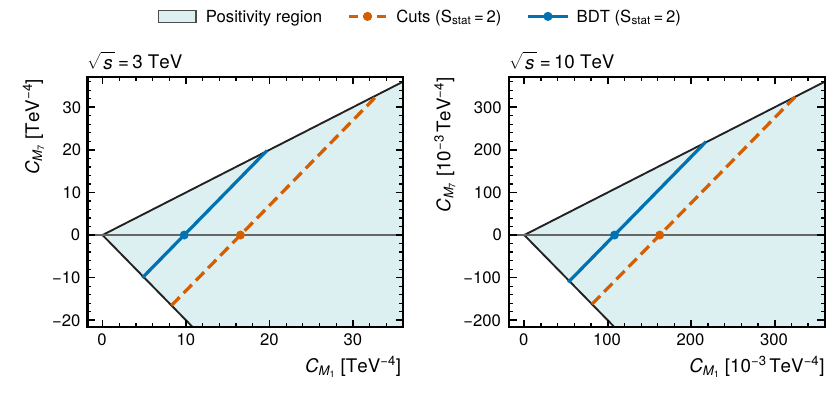}
\caption{Positivity in the $(C_{M_1},C_{M_7})$ plane with all other coefficients zero. The segments mark the first $\Sstat=2$ excess for each selection; the dots are the $M_1$-only thresholds. The shading denotes a theoretical condition, not a confidence region.}
\label{fig:poswedge}\end{figure}

For two external photons, the field strengths in $\mathcal O_{M_1}$ and $\mathcal O_{M_7}$ project onto the same neutral generator. Antisymmetry of the field strength and $(\sigma^3/2)^2=\mathbf{1}/4$ give $\mathcal M_{M_7}=-\mathcal M_{M_1}/2$, where $\mathcal M_i$ is the amplitude per unit $C_i$. Thus the rate depends on $C_{\rm eff}=C_{M_1}-C_{M_7}/2$, including the cross term in $C_{\rm eff}^2$. We verify the factors $-1/2$ and $1/4$ in the interference and squared event weights, respectively. The subprocess energy bound $\sqrt{\hat{s}_{\max,M_1}(C_{\rm eff})}$ from Eq.~\eqref{eq:matching} is inactive at these $\Sstat=2$ crossings. Figure~\ref{fig:poswedge} shows why the two coefficients cannot be measured separately in this channel: at 3 TeV the BDT threshold $C_{\rm eff}=9.785~\mathrm{TeV}^{-4}$ corresponds to $C_{M_1}$ between $4.893$ and $19.57~\mathrm{TeV}^{-4}$ along the segment.

Unlike the counting cancellation in Section~\ref{sec:interference}, this proportionality holds at each phase-space point. Neither a finer binning of the photon distributions nor more events in this channel can resolve the two coefficients at this order. A second process sensitive to a linearly independent combination is needed.

\subsection{One-sided sensitivity.}
Only $C_+$ is relevant on the six nontrivial axes. For a known background we replace the separation $D_2$ by the distance from zero to the positive crossing and define
\begin{equation}
 R_2^{+}=100\left(1-\frac{C_+^{\rm BDT}(2)}{C_+^{\rm cuts}(2)}\right)\% .
\end{equation}
\begin{table}[H]\centering\small
\begin{tabular}{c|rrc|rrc}\hline
 & \multicolumn{3}{c|}{$3~\mathrm{TeV},\ 1~\mathrm{ab}^{-1}$} & \multicolumn{3}{c}{$10~\mathrm{TeV},\ 10~\mathrm{ab}^{-1}$}\\
 $i$ & Cuts & BDT & $R_2^+$ (\%) & Cuts & BDT & $R_2^+$ (\%) \\\hline
\rowinput tables/positivity.tex \hline
\end{tabular}
\caption{Positive $\Sstat=2$ thresholds on the six single-coefficient axes consistent with the full forward bounds. Units are $\mathrm{TeV}^{-4}$ at 3 TeV and $10^{-3}~\mathrm{TeV}^{-4}$ at 10 TeV. Errors on $R_2^+$ are paired MC standard deviations in percentage points.}
\label{tab:pos}\end{table}
Interference can shift the two crossings unequally. For $T_1$ at 10 TeV the BDT reduces the two-sided separation by $27.5\%$, but lowers the positive threshold by $41.0\%$ (Table~\ref{tab:pos}). The interference coefficient changes little between selections, but the smaller BDT background reduces the required excess from 55.49 to 25.96 events. At the resulting smaller positive coefficient, the linear term supplies $64.3\%$ of the excess, up from $52.2\%$ with cuts. The negative crossing lies beyond the cancellation and does not enter the positivity-restricted comparison.

The BDT also gives lower positive thresholds in the normalization test of Section~\ref{sec:profile}. With $\delta_B=10\%$, replacing the nominal crossings in $R_2^+$ by $C_+(2;\delta_B)$ gives reductions of $47.5$--$57.2\%$ at 3 TeV and $49.7$--$58.8\%$ at 10 TeV across these six axes. These are gains relative to the cuts at the same uncertainty.
\FloatBarrier

\section{Summary}\label{sec5}

At 10 TeV, assuming a known irreducible background, interference with the SM supplies $53.3$--$78.1\%$ of the excess at the positive $\Sstat=2$ BDT threshold for the six transverse operators. The quadratic contribution dominates for all seven mixed operators. A large benchmark coefficient can therefore obscure the role of interference near the sensitivity threshold. Background uncertainty moves the threshold to larger coefficient magnitudes and can change which term dominates, as illustrated by $T_6$.

At each energy, a single BDT improves the reach over common kinematic cuts for all thirteen operators, including the four absent from training. The reduction in the separation of the two $\Sstat=2$ thresholds ranges from $20.6$ to $39.6\%$ at 3 TeV and from $26.7$ to $33.4\%$ at 10 TeV. For $T_1$ at 10 TeV the BDT reduces the background by nearly a factor of five with little change in either the interference or the quadratic term. This lowers the excess required to reach the same significance and increases the share supplied by interference at the positive threshold. For $T_5$ the BDT preserves a similar fraction of the quadratic term but loses nearly half the interference.

The partial-wave bound restricts the accepted events at each coefficient. Under the forward positivity conditions of Section~\ref{sec:positivity}, only the positive directions of $M_1,M_3,T_0,T_1,T_2$ and $T_6$ survive when all other coefficients vanish. The relevant measure of sensitivity is then the distance from the SM point to the positive threshold. The BDT reduces this distance by \posThree{} at 3 TeV and \posTen{} at 10 TeV. For $T_1$ at 10 TeV the improvement rises from $27.5\%$ for the two-sided separation to $41.0\%$ for the allowed direction because interference shifts the two thresholds asymmetrically.

Both selections use only six observables from the two highest-energy reconstructed photons. They can be applied without reconstructing the neutrinos or identifying the production topology. The event weights in Eq.~\eqref{eq:weights} allow us to recompute all three contributions as the coefficient and the associated mass bound change. The same simulated events and BDT scores can thus be reused to reinterpret the reach for different luminosities and background uncertainties. An experimental application would also require modelling the beam environment, reducible backgrounds and detector uncertainties.

The cancellation in the $T_7$ event count shifts when we change the selection. For $M_1$ and $M_7$, the degeneracy arises in the amplitude itself. Forward positivity permits either sign of $C_{M_7}$ within the wedge of Eq.~\eqref{eq:poswedge}, even though it excludes a nonzero $C_{M_7}$ in isolation. At the order considered here the amplitudes are proportional at every phase-space point. All coefficient pairs with the same $C_{\rm eff}=C_{M_1}-C_{M_7}/2$ therefore give identical rates and photon distributions. Increasing the integrated luminosity can improve the precision on $C_{\rm eff}$ while leaving the orthogonal direction undetermined. Machine learning can likewise improve sensitivity to $C_{\rm eff}$. Identical photon distributions yield identical score distributions for any classifier, regardless of its complexity. Separating $C_{M_1}$ and $C_{M_7}$ requires a process sensitive to a linearly independent combination.

\section*{Acknowledgments}
This work was supported in part by the National Natural Science Foundation of China under Grants Nos. 12675136, 12575106 and 12147214, the Basic Research Projects of Universities in Liaoning Province (Grant No. LJ212510165024).

\section*{USE OF GENERATIVE AI}
We used GLM-5.4 to generate the research code according to our specifications. GPT-6.2 Astra assisted us in drafting and polishing the manuscript. We have verified all results and take full responsibility for the content of this paper.

\bibliography{references}
\bibliographystyle{JHEP}

\end{document}